\documentclass[
 reprint,
 amsmath,
 amssymb,
 aps,
 floatfix
]{revtex4-2}

\usepackage{graphicx}
\usepackage{dcolumn}
\usepackage{bm}
\usepackage{float}
\usepackage{amsmath}
\usepackage{comment}
\usepackage{breqn}
\usepackage{stfloats}

\begin{document}

\preprint{APS/123-QED}

\title{Phase-Space Ordering as Basis Transformations in Purified Hilbert Space for Pure Quantum States}

\author{Jordan-Lee Shelton}
 \altaffiliation{Physics Department, Loughborough University.}

\date{\today}
\begin{abstract}
    We develop a purified Hilbert space formulation of phase-space functions in which $s$ ordered representations emerge naturally as a basis choice when overlapped with the wave operator. Within this framework, Wigner, $Q$ and $P$ descriptions are formulated from symmetric, anti-normal, and normal ordering basis vectors which span our extended space. To make a connection to either distribution through the appropriate kernel, an anti-linear operator was introduced to ensure conjugation of the wave function in the wave operator picture. The kernel proportional to $Q$ was obtained via the expectation-value approach for generalised anti-normally ordered operators, which is applied to pure configurations. Generalisation to any $s$-ordered phase space distribution was configured into a choice of basis $|\alpha)_{s}$ which, in the wave operator representation, results in kernels that are proportional to the appropriate phase space functions in closed quantum systems. The evolution of our constructed kernels is then applied to a cat state evolved under the Kerr Hamiltonian, presenting results that provide evidence of the proportionality relation between our projection and the phase space formulation. This paper focuses on the application to pure quantum states; the generalisation to any arbitrary density, including mixed states, will be a part of the next paper with open systems.
\end{abstract}

\maketitle
\section{Introduction}\label{sec1}

Phase-space formulations \cite{schleich2015quantum} have a long history, with the Wigner–Weyl \cite{brogaard2015wigner} representation providing a direct connection between operator dynamics and functions on classical phase space. Related representations, including the Husimi $Q$ \cite{Qfunction} and Glauber–Sudarshan $P$ \cite{mattos2025phase} functions, can be understood within the more general Cahill–Glauber $s$-ordered formalism \cite{husimi1940some}. Here, the parameter $s$ specifies the ordering of the corresponding operator representation, with $s=0$, $s=-1$, and $s=+1$ corresponding to symmetric, anti-normal, and normal ordering, respectively. Their dynamical equations are commonly expressed through star products [\cite{moyal1949quantum}-\cite{fairlie1999moyal}], with the Moyal bracket reducing to the classical Poisson bracket in the limit $\hbar\rightarrow0$ \cite{rundle2021overview}. In particular, for sufficiently regular systems, the leading quantum correction to the classical phase-space evolution appears at order $\mathcal{O}(\hbar^2)$ \cite{cahill1969density}. This semi-classical structure provides an important reference point for understanding how quantum and classical dynamics are connected within phase-space formulations.\\

The use of square-root representations of the density operator predates the recent development of the wave-operator formalism considered here. Earlier work investigated square-root factors of the density matrix, including their application to dissipative and Lindblad dynamics \cite{yahalom2006square}, while related approaches have considered unitary descriptions of mixed-state evolution \cite{reznik1996unitary}. More recently, McCaul, Zhdanov and Bondar developed a wave-operator representation \cite{mccaul2023wave} in which the square root of the density operator provides a bridge between Hilbert-space, phase-space and classical descriptions of dynamics. Their formulation also establishes a semi-classical expansion and an explicit connection with the classical limit. Previous work within thermofield dynamics \cite{chaturvedi1999quantum} has established connections between doubled-Hilbert-space representations and phase-space distributions, including transformations between different ordering parameters. The present work investigates these ordering transformations from a wave-operator perspective, focusing on how the corresponding phase-space kernels arise as projections onto ordering-dependent basis states.
\\

Within this framework, the Wigner, Husimi, and Glauber–Sudarshan representations emerge naturally from distinct choices of purified basis states associated with symmetric, anti-normal, and normal ordering, respectively. We denote the wave-function-like representation of the density operator in the purified Hilbert space by $\Omega$ [\cite{bondar2013wigner}-\cite{mccaul2023wave}]. We aim to construct a family of basis states in the purified Hilbert space such that the projection of the wave operator onto each basis yields the corresponding phase space representation, up to a normalisation factor. For a given choice of basis, the corresponding phase-space representation is obtained from the overlap of $\Omega$ with that basis. The ordering parameter $s$ labels the choice of phase-space representation; below are provided the symmetric and anti-normal representations

\begin{gather}\label{eq1}
   \begin{split}
        \Omega_{0}(x,p) = \sqrt{2\pi \hbar}W(x,p)\\
    \Omega_{-1}(\alpha,\alpha^*) = \pi Q(\alpha,\alpha^*).
   \end{split}
\end{gather}

These quantities are proportional to the corresponding Cahill–Glauber $s$-ordered phase-space distributions. Transformations to any arbitrary phase-space picture can be presented via a basis of states within the purified Hilbert space \cite{chaturvedi1999quantum}:

\begin{gather}\label{eq2}
    |\alpha)_{s} = \Phi(s,s')e^{\frac{1}{2}(s'-s)\partial_{\alpha}\partial_{\alpha^*}}|\alpha)_{s'},
\end{gather}

where $\Phi(s,s')$ is a normalisation factor that changes when mapping between any two basis transformations $\Omega_{s'}\rightarrow\Omega_{s}$ in the wave operator picture.
\\

The remainder of this paper is organised as follows. In Sec.\ref{sec2} we introduce the purified Hilbert-space formulation of wave operators together with the associated classical basis states and operator representations. Sec.\ref{sec3} investigates the Bopp operator formulation and how this results in various basis representations related to the respective commutator relations. Sec.\ref{sec4} develops the anti-linear structure underlying the purified formalism and demonstrates how the Wigner kernel emerges from the corresponding reconstructed overlaps. In Sec.\ref{sec5} we construct the anti-normal coherent-state basis and recover the Husimi representation, providing the motivating framework for the generalised $s$-ordered formalism developed in Sec.\ref{sec6}. There, transformations between purified basis states are shown to reproduce the Cahill–Glauber hierarchy and the associated family of $s$-ordered phase-space kernels. In Sec.\ref{sec7} we investigate ordering-dependent dynamics through the corresponding $s$-ordered evolution equations and illustrate their behaviour for Kerr-system evolution in phase space. Finally, Sec.\ref{sec8} discusses the broader implications of interpreting phase-space ordering structures as basis dependence within purified Hilbert space.

\section{Wave Operator Formalism}\label{sec2}

We briefly summarise the wave operator formalism introduced in previous work \cite{mccaul2023wave}, which forms the foundation for the present analysis. In that work, we derived the wave-operator dynamics by purifying the density matrix, yielding a Schrödinger-like evolution in an extended Hilbert space.
\\

Starting from the standard density matrix evolution:

\begin{equation}\label{eq3}
i\hbar \partial_t \hat{\rho} = [\hat{H}, \hat{\rho}],
\end{equation}

where the Hamiltonian $\hat{H}$ is self-adjoint in its definition and could be generalised to an open system \cite{mccaul2017partition}. The wave operator is defined as the ``square root" of the density operator \cite{yahalom2006square}

\begin{gather}\label{eq4}
    \hat{\rho} = \hat{\Omega}\hat{\Omega}^{\dagger}.
\end{gather}

For pure states, we may choose the canonical wave operator \(\hat{\Omega}=\hat{\rho}=|\psi\rangle\langle\psi|\), which is Hermitian. More generally, the factorisation \(\hat{\rho}=\hat{\Omega}\hat{\Omega}^\dagger\) does not require the wave operator to be self-adjoint. For both (Eq.\ref{eq3}-Eq.\ref{eq4}) to be mutually consistent, the wave operator must satisfy:

\begin{gather}\label{eq5}
    i\hbar\partial_{t}\hat{\Omega} = [\hat{H},\hat{\Omega}]-\hat{\Omega}\hat{F},
\end{gather}

which for an arbitrary self-adjoint operator $\hat{F}$ results in Eq.\ref{eq3} (see, \cite{mccaul2023wave} for further details). The process of purification for any arbitrary operator $\hat{O}$ is conducted via an orthonormal time-independent basis $|k\rangle$

\begin{gather}\label{eq6}
    |\hat{O}\rangle = \sum_{k}\hat{O}|k\rangle\otimes|k\rangle,
\end{gather}

where in linear algebra the transformation in Eq.\ref{eq6} \cite{royer1991wigner} is known as row vectorization (\cite{gupta2014matrix},\cite{gilchrist2009vectorization}). Applying this to the operator $\hat{O}=|u\rangle\langle v|$ we find:

\begin{gather}
    |\hat{O}\rangle = \sum_{k}(|u\rangle\langle v|)|k\rangle\otimes|k\rangle\\
    = |u>\otimes\sum_{k}\langle v|k\rangle |k\rangle = |u\rangle \otimes \underbrace{\sum_{k} |k\rangle \langle k}_{\hat{1}}| v^*\rangle\\
    \therefore \ |\hat{O}\rangle = |u\rangle\otimes| v^*\rangle,
\end{gather}

which for general complex states $\{|u\rangle,|v\rangle\}$ we see vectorisation results in a conjugation. This result hints at the presence of our anti-linear operator $\hat{\Gamma}$ introduced in Sec.\ref{sec4}.
\\

Purified operators in Eq.\ref{eq6} serve as a useful framework for exploring the quantum-to-classical correspondence and its manifestation in phase space formulations. Consider the wave operator $\hat{\Omega}$; upon the action of purification, the dynamics is controlled by the evolution in Eq.\ref{eq5}. The combination of Eq.\ref{eq5} and Eq.\ref{eq6} results in a Schrödinger-like evolution of the wave operator state (derived in Appendix.\ref{A6})

\begin{gather}\label{eq7}
    i\hbar\partial_{t}|\hat{\Omega}\rangle = (\hat{H}\otimes\hat{1} - \hat{1}\otimes(\hat{H}+\hat{F})^{T})|\hat{\Omega}\rangle.
\end{gather}

The wave operator is not unique and is defined up to a unitary transformation. Consequently, the phase operator $\hat F$ also transforms under this unitary transformation \cite{mccaul2023wave}.

\begin{equation}
\label{eq8}
\begin{split}
i\hbar\,\partial_{t}|\hat{\Omega}\rangle 
&= \hat{G}|\hat{\Omega}\rangle \\
\hat{G} 
&= \hat{H}\otimes\hat{1} - \hat{1}\otimes(\hat{H}+\hat{F})^{T}
\end{split}
\end{equation}

The operator $\hat G$ \cite{bondar2019koopman} in Eq.\ref{eq8} generates the time evolution of the purified wave operator. It is therefore referred to as the Liouvillian superoperator \cite{Generator}. We use this operator in the following sections to study the dynamics in different phase-space representations.
\\

This framework will now be extended in the present work to treat coherent states and their associated phase-space distributions, in particular to derive expressions for the $Q$-function and its equation of motion.

\section{Bopp Operators and Wave Operator Evolution}\label{sec3}

The Bopp operators are constructed from the position and momentum operators $\mathbf{\hat{x}}$ and $\mathbf{\hat{p}}$. In the purified Hilbert space, they provide a convenient way to construct different phase-space representations through projections onto suitable basis states.
\\

In the purified Hilbert space, the Bopp operators \cite{mccaul2023wave} are defined as

\begin{gather}\label{eq9}
    \begin{split}
        \hat{x} = \frac{1}{2}(\hat{1}\otimes\hat{\textbf{x}}^{T}+\hat{\textbf{x}}\otimes\hat{1}), \ \ \hat{p} = \frac{1}{2}(\hat{\textbf{p}}\otimes\hat{1}+\hat{1}\otimes\hat{\textbf{p}}^{T})\\
        \hat{\theta}= \frac{1}{\hbar}(\hat{1}\otimes\hat{\textbf{x}}^{T}-\hat{\textbf{x}}\otimes\hat{1}), \ \ \hat{\lambda} = \frac{1}{\hbar}(\hat{\textbf{p}}\otimes\hat{1}-\hat{1}\otimes\hat{\textbf{p}}^{T}).
    \end{split}
\end{gather}

These operators satisfy a specific commutation algebra and can be used to construct different basis states.
\\

One choice is the basis $|xp\rangle$ \cite{royer1991wigner}, defined as the simultaneous eigenstates of the commuting operators $\hat{x}$ and $\hat{p}$. This basis provides a representation in terms of the phase-space variables $x$ and $p$. However, the Bopp operators admit other mutually commuting pairs, such as $(\hat{x},\hat{\theta})$ and $(\hat{p},\hat{\lambda})$ [\cite{bondar2013wigner}-\cite{mccaul2023wave}]:

\begin{equation}\label{eq10}
    [\hat{\theta},\hat{\lambda}]=[\hat{x},\hat{\theta}]=[\hat{p},\hat{\lambda}]=0.
\end{equation}

Thus, the choice of basis is not unique and depends on which commuting pair of Bopp operators is selected.
\\

For example, the basis $|x,\theta\rangle$ \cite{cabrera2015efficient} is associated with the commuting pair $(\hat{x},\hat{\theta})$ and is related to $|xp\rangle$ by a Fourier transform:

\begin{equation}\label{eq11}
    |x,\theta\rangle = \frac{1}{\sqrt{2\pi}}\int_{-\infty}^{\infty}e^{i\theta p}|xp\rangle dp.
\end{equation}

The properties of these alternative bases are explored further in the Appendix.\ref{A7}, where their projections onto the wave operator are used to obtain different phase-space representations. For each basis, a mapping can be constructed via partial Fourier transforms \cite{cabrera2015efficient}.

\section{Classical Eigenstates of $\hat{x}$ and $\hat{p}$ alongside their Link to the Wigner Function}\label{sec4}

In this section, we construct the joint eigenstates $|xp\rangle$ of the commuting Bopp operators. We use the Wigner–Weyl structure of the wave-operator formalism and introduce the anti-linear operator $\hat{\Gamma}$ \cite{uhlmann2016anti}, which accounts for the required complex conjugation. The resulting $|xp\rangle$ basis provides the phase-space representation used in the following sections and forms the basis for the coherent-state generalisation developed later.
\\

The action of $\hat{x},\hat{p}$ on the defined classical basis returns a set of eigenvalue equations due to their commuting properties

\begin{gather}\label{eq12}
    \begin{split}
        \hat{x}|xp\rangle = x|xp\rangle\\
        \hat{p}|xp\rangle = p|xp\rangle.
    \end{split}
\end{gather}

We now determine the form of $|xp\rangle$ by expanding it in the position basis.

\begin{gather}\label{eq13}
    |xp\rangle = \int dx_1dx_2 \langle x_1,x_2|xp\rangle |x_{1},x_{2}\rangle.
\end{gather}

In the position representation, the transpose properties of the position and momentum operators are

\begin{gather}
    \hat{\textbf{x}}^{T} = \hat{\textbf{x}} \label{eq14}\\
    \hat{\textbf{p}}^{T} = -\hat{\textbf{p}} \label{eq15}.
\end{gather}

Using these properties in Eq.\ref{eq9}, the Bopp operators $\hat{x}$ and $\hat{p}$ become

\begin{gather}
     \hat{x} = \frac{1}{2}(\hat{\textbf{x}}\otimes\hat{1} +\hat{1}\otimes\hat{\textbf{x}}) \label{eq16}\\
     \hat{p} = \frac{1}{2}(\hat{\textbf{p}}\otimes\hat{1} - \hat{1}\otimes\hat{\textbf{p}}) \label{eq17}.
\end{gather}

These expressions show how the Bopp operators act on the two components of the purified Hilbert space.
\\

The overlap function  $\langle x_1,x_2|xp\rangle$  will be represented as $\psi(x_1,x_2)$

\begin{gather}\label{eq18}
    \psi(x_1,x_2) = \frac{1}{\sqrt{2\pi\hbar}}e^{-\frac{i}{\hbar}p(x_2-x_1)}\delta\left(\frac{x_1+x_2}{2}-x\right),
\end{gather}

derived with more rigour in Appendix.\ref{A1}. Eq.\ref{eq19} can be directly substituted into Eq.\ref{eq14} to yield:

\begin{gather}\label{eq19}
   \begin{split}
        |xp\rangle = \\
        \frac{1}{\sqrt{2\pi\hbar}}\int dx_1dx_2 e^{-\frac{i}{\hbar}p(x_2-x_1)}\delta\left(\frac{x_1+x_2}{2}-x\right)|x_1,x_2\rangle.
   \end{split}
\end{gather}

The use of a Jacobian transformation \cite{mathai1997jacobians} transforms $|xp\rangle$ into a Wigner-Weyl representation (\cite{brogaard2015wigner}-\cite{case2008wigner},\cite{rundle2021overview})

\begin{gather}\label{eq20}
    |xp\rangle = \frac{1}{\sqrt{2\pi\hbar}}\int dy e^{-\frac{i}{\hbar}py}\left|x-\frac{y}{2},x+\frac{y}{2}\right\rangle.
\end{gather}

This definition of the classical basis, when overlapped with pure wave operator states, provides a result similar to the Wigner function, with a caveat in its definition, showing that the conjugate of the wave function is absent. This can be demonstrated for the real pure state $|\phi\rangle$ \cite{reznik1996unitary}, where after purification the wave projector is $|\hat{\Omega}_{\phi}\rangle = |\phi\rangle\otimes|\phi\rangle$:

\begin{equation}\label{eq21}
    \langle xp| \hat{\Omega}_{\phi}\rangle = \\
    \frac{1}{\sqrt{2\pi\hbar}}\int e^{\frac{i}{\hbar}py}\phi\left(x-\frac{y}{2}\right)\phi\left(x+\frac{y}{2}\right)dy \neq W_{\phi}(x,p).
\end{equation}

The obstacle at hand can be eliminated by introducing an anti-linear operator, which, upon evaluation with the overlap, leads to a conjugation of the wave function and thus the Weyl transform \cite{brogaard2015wigner} of $\hat{\Omega}$. 
\\

Define the anti-linear operator as $\hat{\Gamma}$, which obeys the following algebra when applied to a general operator $\hat{O}$ and a complex state $|\psi\rangle$

\begin{equation}
\label{eq22}
\begin{split}
\hat{O}^{T} 
&= \hat{\Gamma}\hat{O}\hat{\Gamma} \\
\hat{\Gamma}^2 
&= \hat{1} \\
\langle x | \hat{\Gamma}^{\dagger} | \psi \rangle 
&= \langle \psi^* | x \rangle
\end{split}
\end{equation}

The anti-linear operator $\hat{\Gamma}$ is introduced to implement complex conjugation within the purified Hilbert space in a consistent operator-based manner. This is essential in capturing the true phase space representation for various ordering configurations.
\\

This structure is closely related to the complex conjugation operator $\hat{K}$[\cite{uhlmann2016anti}-\cite{komorovsky2016new}], commonly associated with time-reversal symmetry in quantum mechanics. Despite not being introduced as a symmetry operation, the inclusion of anti-linearity in our basis construction distinguishes this from previous wave-operator formulations \cite{mccaul2023wave}.
\\

As a consequence of Eq.\ref{eq23}, the position and momentum basis transform as follows under the action of $\hat{\Gamma}$:

\begin{gather}\label{eq23}
    \begin{split}
        \hat{\Gamma}|x\rangle = |x\rangle\\
        \hat{\Gamma}|p\rangle = |-p\rangle.
    \end{split}
\end{gather}

This can be applied to our definition for the classical basis in Eq.\ref{eq21}, transforming it to

\begin{gather}\label{eq24}
    |xp\rangle = \frac{1}{\sqrt{2\pi\hbar}}\int dy e^{-\frac{i}{\hbar}py}|x-\frac{y}{2}\rangle\otimes\hat{\Gamma}|x+\frac{y}{2}\rangle.
\end{gather}

The Wigner function is the main purpose of constructing these basis states for the Bopp operators, where the relationship will be proposed from our purified wave operator. 
\\

For  the prior pure quantum mechanical state, projection onto $|xp\rangle$ results in the correct Wigner-Weyl form \cite{brogaard2015wigner}

\begin{gather}\label{eq25}
    \langle xp|\hat{\Omega}_{\phi}\rangle = \frac{1}{\sqrt{2\pi\hbar}}\int dy e^{\frac{i}{\hbar}py}\phi\left(x-\frac{y}{2}\right)\phi^*\left(x+\frac{y}{2}\right).
\end{gather}

The result of Eq.\ref{eq25} displays the Wigner definition; however, it is scaled by a factor of $\sqrt{2\pi\hbar}$ \cite{cabrera2015efficient} (this is derived differently in \cite{bondar2013wigner} see Eq.7) 

\begin{gather}\label{eq26}
    \langle xp|\hat{\Omega}_{\phi}\rangle = \sqrt{2\pi\hbar}W_{\phi}(x,p).
\end{gather}

Evidencing that, when looking into this purified Hilbert space, the eigenstates formed from our Weyl-symmetrised Bopp operators yield a result directly proportional to the Wigner function \cite{mccaul2023wave} as predicted. This demonstrates the role of the anti-linear structure in recovering the correct phase-space representation.

\section{Construction of Purified Anti-Normal Ordered Basis and Wave Operator Kernel}\label{sec5}

Having established the Wigner representation from Weyl-symmetrised operators, we now generalise this construction to the anti-normal-ordered representation of the wave operator to understand its link to the Husimi $Q$ function.
\\

The Bopp operators that were used to form the Wigner phase space kernel $\Omega_{0}(x,p)$ (symmetric ordering $\{s=0\}$) formed a basis vector $|xp\rangle$ which simultaneously satisfies the operators $\hat{x},\hat{p}$. A similar approach is used to obtain alternative phase-space functions depending on the ordering parameter $s\in[-1,1]$.
\\

Define the basis $|\alpha)_{(-1)}$ which when undergoes an inner product with the state $|\hat{\Omega}\rangle$ yields the kernel $\Omega_{-1}(\alpha,\alpha^*)$ proportional to the Husimi $Q$ function. The proposed state is defined as:

\begin{equation}\label{eq27}
    |\alpha)_{(-1)} = |\alpha,\alpha^*\rangle,
\end{equation}

for which the Bopp ladder operators below can act and produce either derivatives in $\alpha,\alpha^*$ or be eigenfunctions of this specific basis

\begin{equation}
\label{eq28}
\begin{split}
\hat{a}_{L} 
&= \hat{a}\otimes\hat{1} \\
\hat{a}_{R} 
&= \hat{1}\otimes\hat{a} \\
\hat{\eta} 
&= (\hat{1}\otimes(\hat{a}^T)^\dagger - \hat{a}^\dagger\otimes\hat{1}) \\
\hat{\nu} 
&= (\hat{a}\otimes\hat{1} - \hat{1}\otimes\hat{a}^T),
\end{split}
\end{equation}

where each constricted operator acts accordingly on our basis:

\begin{gather}
    \begin{split}
        \hat{a}_{L}|\alpha)_{(-1)}= \alpha |\alpha)_{(-1)}\\
        \hat{a}_{R}|\alpha)_{(-1)} = \alpha^*|\alpha)_{(-1)}\\
        \hat{\eta}|\alpha)_{(-1)} = -\partial_{\alpha}|\alpha)_{(-1)}\\
        \hat{\nu}|\alpha)_{(-1)}= -\partial_{\alpha^*}|\alpha)_{(-1)}.
    \end{split}
\end{gather}

These configurations are superpositions of the Weyl-symmetric Bopp operators \cite{rundle2021overview} $\{\hat{x},\hat{p},\hat{\theta},\hat{\lambda}\}$ inspired by their commutator algebra being linked via a factor of $i\hbar$.
\\

Just as we obtained the evolution for $|xp\rangle$ via Weyl-symmetrised operators, we evolve our purified coherent basis using the anti-normal-order representation \cite{schleich2015quantum}. For example, the Hamiltonian would yield the form:

\begin{gather}\label{eq29}
    :\hat{H}(\hat{a},\hat{a}^\dagger):_{AN} = \sum_{n,m}c^{(-1)}_{nm}\hat{a}^{m}(\hat{a}^\dagger)^n,
\end{gather}

 where upon extension to our purified Hilbert space $\mathcal{H}\in \mathcal{H}\otimes\mathcal{H}$ uses the properties:

\begin{gather}\label{eq30}
    \begin{split}
        :\hat{H}(\hat{a},\hat{a}^\dagger):_{AN} \otimes\hat{1} = \hat{H}(\hat{a}_{L},\hat{a}^\dagger_{L})\\
        \hat{1}\otimes :\hat{H}^{T}(\hat{a},\hat{a}^\dagger):_{AN} = \hat{H}(\hat{a}_{R}^\dagger,\hat{a}_{R}),
    \end{split}
\end{gather}

where a similar approach is carried out for Weyl-symmetrised operator functions to recover Wigner dynamics \cite{mccaul2023wave}.
\\

Applying this now to the evolution of our wave operator state in Eq.\ref{eq5} results in

\begin{gather}\label{eq31}
    i\hbar\partial_t|\hat{\Omega}\rangle = (\hat{H}(\hat{a}_{L},\hat{a}^\dagger_{L}) - \hat{H}(\hat{a}_{R}^\dagger,\hat{a}_{R})-\hat{F}(\hat{a}_{R}^\dagger,\hat{a}_{R}))|\hat{\Omega}\rangle,
\end{gather}

applying the bra of the purified coherent state $|\alpha)_{(-1)}$ results in the following evolution where we label ${}_{(-1)}(\alpha|\hat{\Omega}\rangle = \Omega_{-1}(\alpha,\alpha^*)$:

\begin{equation}
\label{eq32}
\begin{aligned}
i\hbar\partial_t\,{}_{(-1)}(\alpha|\hat{\Omega}\rangle
={}& {}_{(-1)}(\alpha|
\Bigl(
\hat{H}(\hat{a}_{L},\hat{a}_{L}^{\dagger})
\\
&\quad - \hat{H}(\hat{a}_{R}^{\dagger},\hat{a}_{R})
\\
&\quad - \hat{F}(\hat{a}_{R}^{\dagger},\hat{a}_{R})
\Bigr)|\hat{\Omega}\rangle
\\
i\hbar\,\partial_t\Omega_{-1}(\alpha,\alpha^*)
={}& \Bigl(
H(\alpha+\partial_{\alpha^*},\alpha^*)
\\
&\quad - H(\alpha,\alpha^*+\partial_{\alpha})
\\
&\quad - F(\alpha,\alpha^*+\partial_{\alpha})
\Bigr)
\Omega_{-1}(\alpha,\alpha^*)
\end{aligned}
\end{equation}

This can be further simplified using the Moyal star product \cite{rundle2021overview} for the anti-normal ordering parameter $s=-1$, which has the following properties

\begin{equation}
\label{eq33}
\begin{split}
f(\alpha,\alpha^*) \star_{-1} g(\alpha,\alpha^*) 
&= f \exp\!\bigl(\overleftarrow{\partial_{\alpha}}
\,\overrightarrow{\partial_{\alpha^*}}\bigr) g \\
&= f(\alpha+\partial_{\alpha^*},\alpha^*)\, g(\alpha,\alpha^*) \\
&= g(\alpha,\alpha^*+\partial_{\alpha})\, f(\alpha,\alpha^*).
\end{split}
\end{equation}

Applying these properties to our evolution in Eq.\ref{eq38}, it provides some insight into the dynamics of our constructed kernel $\Omega_{-1}(\alpha,\alpha^*)$

\begin{equation}
\label{eq34}
\begin{split}
\partial_{t}\Omega_{-1}(\alpha,\alpha^*) 
&= \{\{H,\Omega_{-1}\}\} 
+ \frac{i}{\hbar}\Omega_{-1}(\alpha,\alpha^*)\star_{-1}F(\alpha,\alpha^*) \\
\{\{H,\Omega_{-1}\}\} 
&= \frac{1}{i\hbar}\bigl(H\star_{-1}\Omega_{-1} - \Omega_{-1}\star_{-1}H\bigr).
\end{split}
\end{equation}

The evolution displayed in Eq.\ref{eq34} is the anti-normally ordered Moyal bracket (\cite{concise},\cite{rundle2021overview}) for phase space kernel $\Omega_{-1}$. This arises when a system is evolved using the Husimi representation $Q(\alpha)$, which puts a restraint on our description that

\begin{gather}\label{eq35}
    \Omega_{-1}(\alpha,\alpha^*) \propto Q(\alpha,\alpha^*).
\end{gather}

The constant of proportionality linking our anti-normally ordered projection onto the wave operator and the Husimi representation is detailed in Appendix.\ref{A8}, arriving at the result:

\begin{equation}\label{eq36}
    \Omega_{-1}(\alpha,\alpha^*) = \pi Q(\alpha,\alpha^*).
\end{equation}

\subsection{Wave Operator Representation for Generalised $s$ Ordered Phase Space Functions}\label{sec6}

The previous constructions suggest that different phase-space representations arise from different choices of basis in the purified Hilbert space.
\\

We therefore propose the following general mapping between basis:

\begin{gather}\label{eq37}
    |\alpha)_{s} =\Phi(s,s') e^{\frac{(s'-s)}{2}\partial_{\alpha}\partial_{\alpha^*}}|\alpha)_{s'}.
\end{gather}

Since the Gaussian differential operator is not norm-preserving, a normalisation factor $\Phi(s,s')$ is required to maintain the resolution of identity (see A.\ref{A3}) and ensure that the transformed basis represents the same physical operator. 
\\

The present work considers this relationship within the wave-operator formulation, in which phase-space functions are obtained through projections of the purified wave operator onto ordering-dependent basis states. Unlike a formulation based directly on a vectorised density operator \cite{cahill1969density}, the wave-operator representation retains the freedom associated with its non-unique factorisation, including right-unitary transformations of the form \(\hat{\Omega}\rightarrow\hat{\Omega}\hat U\). The wave-operator dynamics also contain the additional operator freedom introduced through \(\hat F\). Our purpose is therefore to use the ordering hierarchy as a transformation \cite{chaturvedi1999quantum} of purified basis states and examine the resulting phase-space projections in this wave-operator setting.
\\

The form of $\Phi(s,s')$ can be determined by looking into cases which are known. For example, in Appendix.\ref{A9} $s=0, s'=-1$ are considered which results in:

\begin{equation}\label{eq38}
    \Phi(0,-1) = \frac{1}{\sqrt{2\pi\hbar}},
\end{equation}

preserving the correct normalisation for our Wigner-Weyl transform \cite{brogaard2015wigner} of $\hat{\Omega}$ in Eq.\ref{eq27}.
\\

An interesting consequence of this basis mapping is that the normalisation function becomes its reciprocal under the exchange of $s\leftrightarrow s'$

\begin{equation}\label{eq39}
    \Phi(s,s') = \frac{1}{\Phi(s',s)}.
\end{equation}

The axiom in Eq.\ref{eq39} ensures the invertibility of the transformation, while the composition property

\begin{equation}\label{eq40}
\Phi(s,s')\,\Phi(s',s'') = \Phi(s,s'')
\end{equation}

demonstrates that the transformations form a closed and associative structure across all ordering parameters. This isn't an independent degree of freedom; it accounts for the change in normalisation when transitioning between representations.
\\

The generalised form of $\Phi(s,s')$ is derived in Appendix.\ref{A9} and allows the span of $\{|\alpha)_{s}\}$ states to be represented via a single transformation:

\begin{gather}\label{eq41}
    |\alpha)_{s} = (2\pi\hbar)^{\frac{1}{2}(\phi(s)-\phi(s'))}e^{\frac{1}{2}(s'-s)\partial_{\alpha}\partial_{\alpha^*}}|\alpha)_{s'}.
\end{gather}

Making use of this basis construction, we can now find a kernel in the wave operator representation that yields something proportional to the Glauber P function. Consider setting $s=+1$, which corresponds to normal ordering, and set $s'=-1$

\begin{gather}\label{eq42}
    |\alpha)_{+1} = e^{-\partial_{\alpha}\partial_{\alpha^*}}|\alpha)_{(-1)},
\end{gather}

apply the wave operator state $|\hat{\Omega}\rangle$ to both sides to construct the normal ordered kernel $\Omega_{+1}(\alpha,\alpha^*)$

\begin{equation}
\label{eq43}
\begin{aligned}
\langle\hat{\Omega}|\alpha)_{+1} 
&= \pi \underbrace{e^{-\partial_{\alpha}\partial_{\alpha^*}}Q(\alpha,\alpha^*)}_{P(\alpha,\alpha^*)} \\
\therefore\quad \Omega_{+1}(\alpha,\alpha^*) 
&= \pi P(\alpha,\alpha^*).
\end{aligned}
\end{equation}

The Wigner, Husimi and Glauber-Sudarshan kernels therefore arise as special cases of a single family of purified basis states. Transformations between phase-space representations correspond to differential deformations of the underlying purified basis states, while the associated kernels remain projections of the same wave operator. From this perspective, operator ordering is reinterpreted as basis dependence within purified Hilbert space rather than as an external quantisation prescription.

\section{Kerr Evolution of Purified Phase-Space Kernels}\label{sec7}

This section will focus on demonstrating how the generalised phase space kernel $\Omega_{s}(\alpha,\alpha^*)$ relates to its corresponding representation via application to a physical system.
\\

The Hamiltonian used is the QHO with the additional Kerr dynamics \cite{kerr} ($\hat{H}=\hat{H}_{0}+\hat{H}_{\text{Kerr}}$), which is non-linear in nature:

\begin{gather}\label{eq44}
    \begin{split}
        \hat{H}_{\text{Kerr}} = \chi(\hat{a}^\dagger\hat{a})^2,
    \end{split}
\end{gather}

which, depending on the choice of operator ordering, will affect the dynamics of our generalised kernel.
\\

The wave operator state is constructed from the known cat state \cite{yurke1986generating}, which is pure in nature:

\begin{equation}\label{eq45}
    |\phi_{\text{cat}}\rangle = \frac{1}{\sqrt{2(1+e^{-2|\alpha_{0}|^2}})}(|\alpha_{0}\rangle+|-\alpha_{0}\rangle),
\end{equation}

where the state $|\hat{\Omega}\rangle$ can now obtained via canonical purification \cite{gilchrist2009vectorization} displayed in Eq.\ref{eq6} yielding:

\begin{equation}\label{eq46}
    |\hat{\Omega}\rangle = \\
    \frac{1}{{2(1+e^{-2|\alpha_{0}|^2}})}(|\alpha_{0})_{(-1)}+|\alpha_0,-\alpha_0\rangle+|-\alpha_0,\alpha_0\rangle+|-\alpha_{0})_{(-1)}).
\end{equation}

The initial Schrödinger-cat state is an even-parity state, satisfying \(\hat\Pi|\psi_{\mathrm{cat}}\rangle=|\psi_{\mathrm{cat}}\rangle\), where \(\hat\Pi=(-1)^{\hat a^\dagger\hat a}\) is the physical parity operator. Since the Kerr Hamiltonian commutes with parity, this symmetry is preserved upon evolution. The corresponding parity properties of the purified wave operator state are examined in the Appendix.\ref{A12}
\\

The wave operator state can be seen to be constructed in terms of the anti-normally ordered basis, which can be evolved under Eq.\ref{eq44} to obtain $|\hat{\Omega}(t)\rangle$.
\\

To validate the relations between our kernels and the phase-space family in Eq.\ref{eq1}, we plot the evolutions side by side to verify the proposed relationships. 

\begin{figure}[H]
    \centering
    \includegraphics[width=1.21\columnwidth]{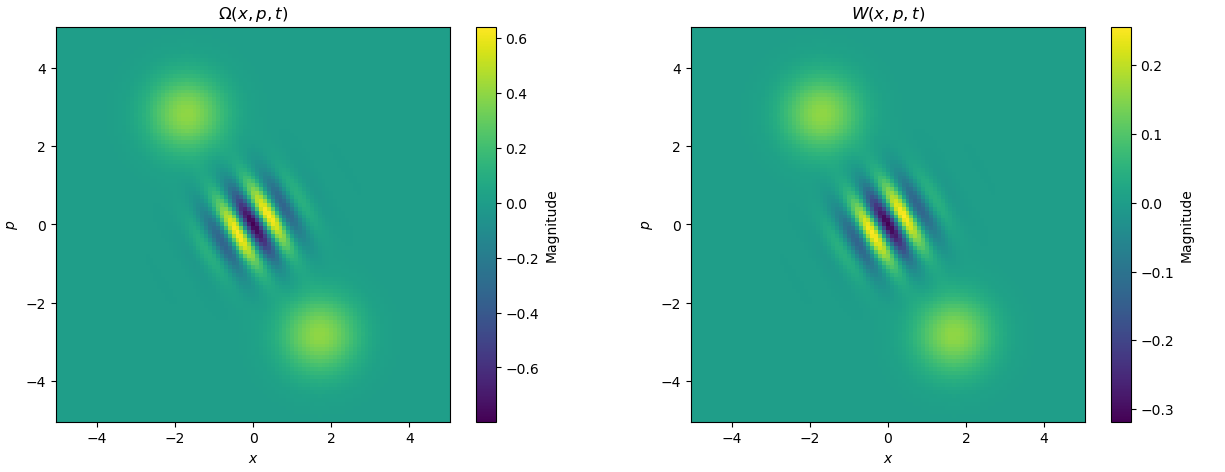}

    \includegraphics[width=1.21\columnwidth]{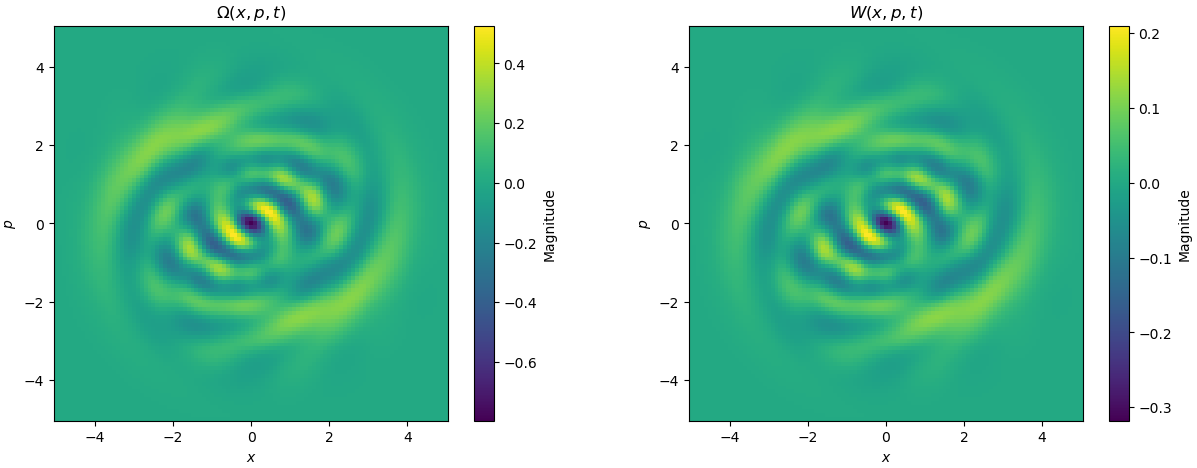}

    \includegraphics[width=1.21\columnwidth]{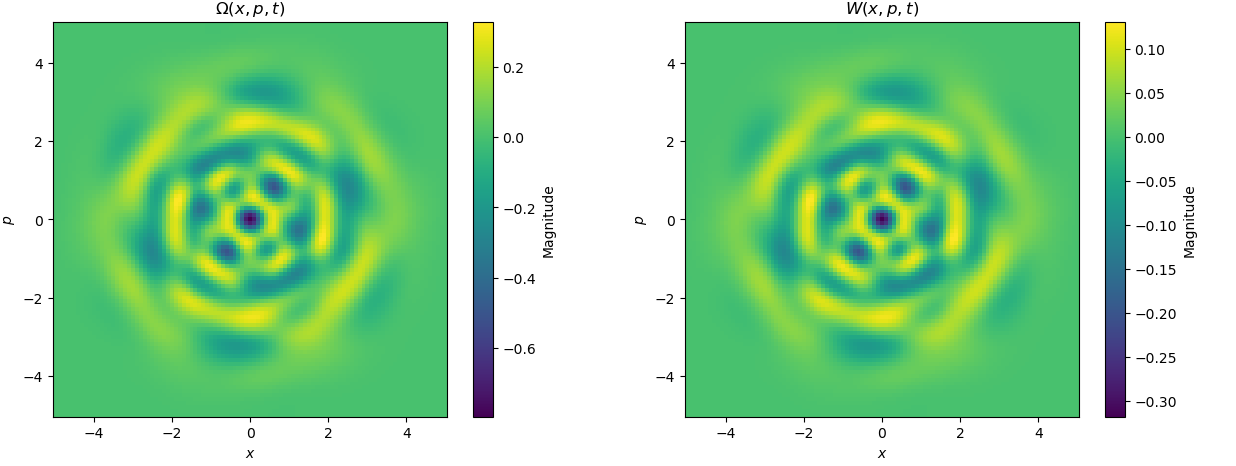}

    \caption{Phase-space evolution of the purified wave-operator kernel and the Wigner function under Kerr dynamics. The left column shows the kernel \(\Omega(x,p,t)\), obtained by projecting the time-evolved purified wave-operator state onto the symmetrically ordered basis \(|xp\rangle\). The middle column shows the corresponding Wigner function \(W(x,p,t)\), evolved using the symmetric Moyal bracket. The rows correspond to the evolution times \(t=0\), \(t=10\), and \(t=15\). The Kerr Hamiltonian is \(\hat H_{\mathrm{Kerr}}=\chi(\hat a^\dagger\hat a)^2\), with \(\chi=0.5\) and initial coherent-state amplitude \(\alpha_0=1.2+2i\). The comparison tests the proportionality between the purified kernel and the Wigner function predicted by Eq.\ref{eq26}. }
    \label{fig1}
\end{figure}

Fig.\ref{fig1} demonstrates the agreement between the purified wave-operator kernel and the Wigner function during Kerr evolution. Across the three sampled times, both representations exhibit corresponding phase-space structures, including the increasingly intricate interference patterns generated by the non-linear dynamics. To quantify this agreement, we evaluate the pointwise ratio \(\Omega(x,p,t)/W(x,p,t)\) wherever the denominator is non-zero and numerically well resolved. The ratio is consistent with \(\sqrt{2\pi\hbar}\), in agreement with the analytical relation derived in Eq.\ref{eq26}. This result supports the interpretation that the symmetrically ordered basis projection recovers the Wigner representation scaled by the appropriate normalisation factor.

\begin{figure}[H]
    \centering
    \includegraphics[width=1.05\linewidth]{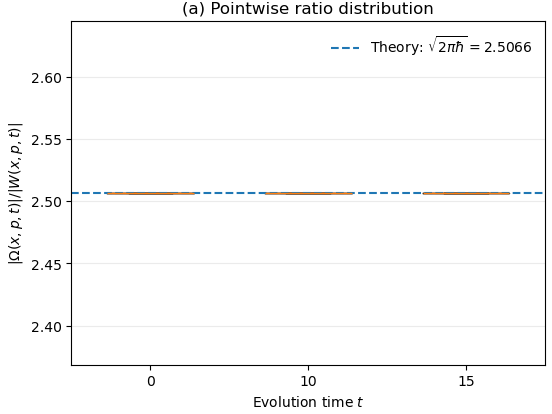}

    \includegraphics[width=1.05\linewidth]{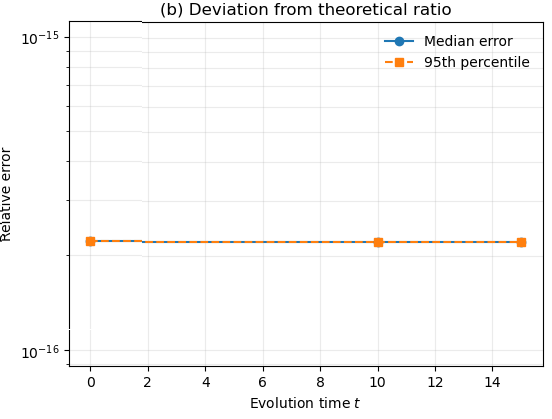}

    \caption{Numerical verification of the proportionality between the purified wave-operator kernel and the Wigner function under Kerr evolution. (a) Distribution of the pointwise ratio \(\Omega(x,p,t)/W(x,p,t)\) at evolution times \(t=0,10,15\), with the analytical prediction \(\sqrt{2\pi\hbar}\) indicated by the dashed line. (b) Median and 95th-percentile relative errors with respect to the predicted proportionality.}
    \label{fig2}
\end{figure}

The numerical distributions in Fig.\ref{fig2} provide a quantitative assessment of the proportionality between the purified wave-operator kernel and the Wigner function shown in Eq.\ref{eq26}. The ratio remains consistent with the analytically predicted normalisation across the sampled evolution times, demonstrating that the relationship is preserved during Kerr evolution.

\section{Discussion}\label{sec8}

The present work demonstrates that different phase-space orderings can be represented as different basis choices within a purified Hilbert-space framework. By representing operators as state-like objects through the wave-operator formalism [\cite{mccaul2023wave}-\cite{case2008wigner}-\cite{bondar2013wigner}], the Wigner, Husimi, and Glauber–Sudarshan representations emerge naturally from overlaps with distinct purified basis states $|\alpha)_{s}$. This provides a unified perspective in which the differences between phase-space distributions are attributed to transformations between basis representations of the wave operator projection.
\\

A central feature of this construction is the introduction of the anti-linear operator $\hat{\Gamma}$ \cite{uhlmann2016anti}, which ensures the correct conjugation structure required to recover physically meaningful phase-space kernels. Within the classical $|xp\rangle$ basis, the inclusion of this anti-linear mapping allows the overlap with the purified wave operator to reproduce the Wigner–Weyl transform directly scaled by $\sqrt{2\pi\hbar}$ \cite{cabrera2015efficient}. This highlights that the appearance of conventional phase-space distributions is not solely a consequence of operator ordering rules but also depends on the underlying structure of the purified representation.
\\

The extension to coherent-state bases further demonstrates the versatility of the framework. The anti-normal basis generates a kernel proportional to the Husimi $Q$ function, while differential transformations between basis states reproduce the broader Cahill–Glauber hierarchy [\cite{schleich2015quantum}-\cite{rundle2021overview}]. Consequently, the ordering parameter $s$ acquires a geometric interpretation as a coordinate labelling a family of purified basis states. From this perspective, transitions between phase-space representations correspond to basis deformations rather than fundamentally distinct descriptions of quantum mechanics.
\\

The Kerr-evolution \cite{kerr} example provides numerical evidence supporting this interpretation. The agreement between the constructed kernels and their corresponding phase-space distributions suggests that the purified formalism preserves the dynamical content of conventional phase-space approaches. In particular, the anti-normal kernel reproduces Husimi dynamics, while the symmetrically ordered \cite{schleich2015quantum} kernel displays behaviour consistent with the Wigner representation. These results indicate that the framework is capable of capturing both static and dynamical properties of phase-space descriptions within a single operator-theoretic structure.
\\

Despite these promising features, several aspects of the formalism warrant further investigation. The present work focuses primarily on single-mode systems and relies on a specific class of purified basis constructions. A more rigorous analysis of the normalisation factor $\Phi(s,s')$ would strengthen the mathematical foundations of the approach. In addition, the treatment has been restricted to closed-system dynamics, leaving open the question of how ordering-dependent kernels behave in dissipative or non-Markovian environments.
\\

The principal advantage of the present formulation is that it unifies the entire family of $s$-ordered phase-space distributions within a single purified Hilbert-space framework, where different quasi-probability representations emerge as basis choices of the same wave operator rather than as independent constructions associated with externally imposed ordering prescriptions.
\\

A natural next step is to extend the formalism to non-linear and dissipative systems, including Markovian and non-Markovian environments. Such systems introduce additional complexity because the evolution of the density operator \cite{Liouville}, and therefore the wave operator, is no longer described by the closed-system dynamics considered here. The basis construction developed in this work could provide a common framework for comparing how different \(s\)-ordered phase-space representations describe these open-system dynamics \cite{cabrera2015efficient}. This may be useful for identifying how ordering-dependent features change under dissipation and for studying the quantum-to-classical transition in non-linear open systems.
\\

Overall, the results presented here suggest that purified Hilbert space offers a natural setting in which phase-space distributions can be viewed as different representations of a common underlying object. This reinterpretation provides a unified framework linking operator ordering, quasi-probability distributions, and wave-operator dynamics, while opening new avenues for understanding quantum-classical correspondence [\cite{concise}-\cite{mccaul2023wave}] from the perspective of basis transformations in an enlarged Hilbert space.

\appendix 

\subsection{Proof of the Classical Basis Ansatz $|xp\rangle$}\label{A1}

In this appendix, we provide a detailed justification for the ansatz introduced previously, which defines the simultaneous eigenstates $|x p\rangle$ of the Bopp operators $\hat{x}$ and $\hat{p}$. These states are key to connecting the purified wave operator formalism to phase space representations.
\\

Recall that the Bopp operators are defined on the new  Hilbert space as:

\begin{equation*}
\hat{x} = \frac{1}{2}(\hat{x}_1 + \hat{x}_2), \quad \hat{p} = \frac{1}{2}(\hat{p}_1 - \hat{p}_2),
\end{equation*}

where $\hat{x}_i, \hat{p}_i$ act on the individual Hilbert spaces labelled by indices $i = 1,2$. They satisfy canonical commutation relations on their respective spaces.
\\

Our goal is to find the joint eigenstates $|x p\rangle$ satisfying

\begin{equation*}
\hat{x} |x p \rangle = x |x p \rangle, \quad \hat{p} |x p \rangle = p |x p \rangle,
\end{equation*}

with eigenvalues $x, p \in \mathbb{R}$.
\\

We express $|x p\rangle$ in the position basis $\{|x_1, x_2\rangle\}$ via the wave function:

\begin{equation*}
\psi(x_1, x_2) := \langle x_1, x_2 | x p \rangle.
\end{equation*}

Using the representations $\hat{x}_i = x_i$, and $\hat{p}_i = -i\hbar \frac{\partial}{\partial x_i}$, the eigenvalue equations become:

\begin{align*}
\hat{x} \psi(x_1, x_2) &= \frac{x_1 + x_2}{2} \psi(x_1, x_2) = x \psi(x_1, x_2), \\
\hat{p} \psi(x_1, x_2) &= \frac{1}{2} \left( -i\hbar \frac{\partial}{\partial x_1} + i\hbar \frac{\partial}{\partial x_2} \right) \psi(x_1, x_2) = \\
p \psi(x_1, x_2).
\end{align*}

From the first equation, we conclude that $\psi(x_1, x_2)$ must vanish unless the average coordinate

\begin{equation*}
X = \frac{x_1 + x_2}{2}
\end{equation*}

equals $x$. This motivates use of the ansatz $\psi(x_1,x_2)$:

\begin{equation*}
\psi(x_1, x_2) = f(x_r) \, \delta(X - x),
\end{equation*}

where $x_r = x_2 - x_1$ is the relative coordinate and $f$ is an undetermined function.
\\

We now analyse the second eigenvalue equation. Expressing derivatives in terms of $X$ and $x_r$:

\begin{equation*}
\frac{\partial}{\partial x_1} = \frac{1}{2} \frac{\partial}{\partial X} - \frac{\partial}{\partial x_r}, \quad
\frac{\partial}{\partial x_2} = \frac{1}{2} \frac{\partial}{\partial X} + \frac{\partial}{\partial x_r},
\end{equation*}

so the operator $\hat{p}$ acts as:

\begin{equation*}
\hat{p} \psi = \frac{i\hbar}{2} \left( \frac{\partial}{\partial x_2} - \frac{\partial}{\partial x_1} \right) \psi = i\hbar \frac{\partial}{\partial x_r} \psi.
\end{equation*}

Since $\delta(X - x)$ is independent of $x_r$, the derivative acts only on $f(x_r)$, yielding the equation:

\begin{equation*}
i\hbar \frac{d}{d x_r} f(x_r) = p f(x_r).
\end{equation*}

This is a first-order ODE with the solution:

\begin{equation*}
f(x_r) = A \exp\left( -\frac{i}{\hbar} p x_r \right),
\end{equation*}

where $A$ is a normalisation constant.

Thus, the eigenstate wave function becomes:

\begin{equation*}
\psi(x_1, x_2) = A \exp\left( -\frac{i}{\hbar} p (x_2 - x_1) \right) \delta\left( \frac{x_1 + x_2}{2} - x \right).
\end{equation*}

To determine $A$, we impose orthonormality in the continuous basis:

\begin{equation*}
\langle x p | x' p' \rangle = \delta(x - x') \delta(p - p'),
\end{equation*}

which leads to the standard choice:

\begin{equation*}
A = \frac{1}{\sqrt{2\pi\hbar}}.
\end{equation*}

Thus, we have rigorously shown that the ansatz

\begin{align*}
\boxed{
\langle x_1, x_2 | x p \rangle =\frac{1}{\sqrt{2 \pi \hbar}} \exp\left( -\frac{i}{\hbar} p (x_2 - x_1) \right) \delta\left( \frac{x_1 + x_2}{2} - x \right)
} 
\end{align*}

is the unique simultaneous eigenfunction of the Bopp operators $\hat{x}$ and $\hat{p}$ with eigenvalues $x$ and $p$ up to the chosen normalisation and phase convention.
\\

This classical basis underpins the phase space representation of purified wave operators discussed in the main text.

\subsection{Derivation of the Overlap Function $\langle x p | \alpha)_{(-1)}$}\label{A2}

First consider the classical basis $|xp\rangle$ expressed in the position representation using the anti linear operator $\hat{\Gamma}$:

\begin{equation*}
| x p \rangle = \frac{1}{\sqrt{2 \pi \hbar}} \int dy \, e^{-\frac{i}{\hbar} p y} \left| x - \frac{y}{2} \right\rangle \otimes \hat{\Gamma} \left| x + \frac{y}{2} \right\rangle.
\end{equation*}

The overlap of its bra with our purified coherent state $|\alpha)_{(-1)}$ yields:

\begin{align*}
\langle x p | \alpha)_{(-1)} 
&= \frac{1}{\sqrt{2 \pi \hbar}} \int dy \, e^{\frac{i}{\hbar} p y} \langle x - \frac{y}{2}, x + \frac{y}{2} | \hat{\Gamma}^\dagger | \alpha)_{(-1)}.
\end{align*}

Recall $\hat{\Gamma}$ is anti-linear, and for coherent states satisfies

\begin{equation*}
\langle \phi|\hat{\Gamma}^{\dagger} | z^* \rangle = \langle z|\phi\rangle,
\end{equation*}

where $| z \rangle$ is the usual coherent state, and this adapts the identity in Eq.\ref{eq23}.
\\

Since this state can be represented as 

\begin{gather*}
    |\alpha)_{(-1)} = |\alpha,\alpha^*\rangle
\end{gather*}

we have the following overlap function for the purified coherent space

\begin{align*}
\langle x p | \alpha)_{(-1)} = \frac{1}{\sqrt{2 \pi \hbar}} \int dy \, e^{\frac{i}{\hbar} p y} \langle x - \frac{y}{2} | \alpha \rangle \langle \alpha| x + \frac{y}{2} \rangle.
\end{align*}

where we used the complex conjugation implicit in the anti-linear map.
\\

The coherent state wave function in position representation is

\begin{align*}
\psi_\alpha(x) := \langle x | \alpha \rangle = \\
\left(\frac{1}{\pi \hbar}\right)^{1/4} \exp\left[-\frac{(x - x_\alpha)^2}{2\hbar} + \frac{i}{\hbar} p_\alpha \left(x - \frac{x_\alpha}{2}\right)\right],
\end{align*}

with $\alpha = \frac{1}{\sqrt{2\hbar}} (x_\alpha + i p_\alpha)$.
\\

Substitution of the coherent state wave function into the integral reduces to:

\begin{align*}
\langle x p | \alpha)_{(-1)}
&= \frac{1}{\sqrt{2 \pi \hbar}} \int dy \, e^{\frac{i}{\hbar} p y} \psi_\alpha \left(x - \frac{y}{2}\right) \psi^*_\alpha\left(x + \frac{y}{2}\right).
\end{align*}

The integral is a standard Gaussian integral with a linear complex phase:

\begin{equation*}
\int_{-\infty}^\infty dy \, e^{ - a y^2 + b y } = \sqrt{\frac{\pi}{a}} e^{\frac{b^2}{4a}},
\end{equation*}

where here
$
a = \frac{1}{4 \hbar}, \quad b = -\frac{i}{\hbar} p.
$
\\

Evaluating,

\begin{equation*}
\int dy \, e^{-\frac{y^2}{4\hbar} - \frac{i}{\hbar} p y} = \sqrt{4 \pi \hbar} \exp\left(- \frac{p^2}{\hbar} \right).
\end{equation*}

Putting it all together,

\begin{align*}
\langle x p | \alpha)_{(-1)}
&= \frac{\sqrt{4 \pi \hbar}}{\sqrt{2 \pi \hbar} \sqrt{\pi \hbar}} e^{-\frac{(x - x_\alpha)^2}{\hbar} - \frac{(p-p_{\alpha})^2}{\hbar}}.
\end{align*}

Hence,
\begin{equation*}
\boxed{
\langle x p | \alpha)_{(-1)} = \sqrt{\frac{2}{\pi\hbar}} \, \exp \left[-\frac{(x - x_\alpha)^2}{\hbar} -\frac{(p-p_\alpha)^2}{\hbar}\right].
}
\end{equation*}

\subsection{Resolution of Identity for General Phase Space States $|\alpha)_{s}$}\label{A3}

We seek to establish a general resolution of the identity for arbitrary ordering parameter $s\in[-1,1]$. To do so, we make use of the known resolutions corresponding to the three special cases $s=-1$, $s=0$ and $s=+1$, together with the transformation properties of purified $s$-ordered states $|\alpha)_{(s)}$ under parameter exchange.
\\

We begin by recalling the three known resolutions of the identity. For $s=-1$, the resolution is given by
\begin{equation*}
(\hat{1}\otimes\hat{1})_{(-1)}
=
\frac{1}{\pi}
\int d^2\alpha\,
|\alpha)_{(-1)}
{}_{(+1)}(\alpha|.
\end{equation*}

For symmetric ordering, corresponding to $s=0$, we have
\begin{gather*}
(\hat{1}\otimes\hat{1})_{(0)}
=
2\hbar
\int d^2\alpha\,
|\alpha)_{(0)}
{}_{(0)}(\alpha|\\
= \int dxdp \ |xp\rangle\langle xp|.
\end{gather*}

Finally, for $s=+1$, the resolution takes the form
\begin{equation*}
(\hat{1}\otimes\hat{1})_{(+1)}
=
\frac{1}{\pi}
\int d^2\alpha\,
|\alpha)_{(+1)}
{}_{(-1)}(\alpha|.
\end{equation*}

These three expressions provide the starting point for constructing the resolution at an arbitrary value of the ordering parameter. In particular, since the resolutions at the endpoint values are already known, we aim to express the general resolution in terms of an overall normalisation function.
\\

We therefore propose the general form
\begin{equation*}
(\hat{1}\otimes\hat{1})_{(s)}
=
N(s)
\int d^2\alpha\,
|\alpha)_{(s)}
{}_{(-s)}(\alpha|,
\end{equation*}

where $N(s)$ is an unknown function of the ordering parameter which we shall determine.
\\

To proceed, we recall that $s$ ordered states are related through the transformation in Eq.\ref{eq38}

\begin{equation*}
|\alpha)_{(s)}
=
\Phi(s,s')
\exp\left[
\frac{1}{2}(s'-s)D_\alpha
\right]
|\alpha)_{(s')},
\end{equation*}

where $D_\alpha$ denotes the complex differential deformation operator,

\begin{equation*}
D_\alpha
=
\partial_\alpha\partial_{\alpha^*}.
\end{equation*}

We will consider the inner product between the two arbitrary states $|\beta^*)_{(s')}$ and $|\gamma)_{(s')}$, for which the bra of the first becomes ${}_{(s')}(\beta|$.
\\

Insertion of our general resolution permits overlaps with the states within the construction: 

\begin{equation*}
{}_{(s')}(\beta|\alpha)_{(s)}
=
\Phi(s,-1)
\exp\left[
-\frac{1}{2}(1+s)D_\alpha
\right]
{}_{(s')}(\beta|\alpha)_{(-1)},
\end{equation*}

and, similarly,

\begin{equation*}
{}_{(-s)}(\alpha|\gamma)_{(s')}
=
\Phi^{*}(-s,+1)
\exp\left[
\frac{1}{2}(1+s)D_\alpha
\right]
{}_{(+1)}(\alpha|\gamma)_{(s')}.
\end{equation*}

To simplify the subsequent expressions, we introduce two functions which represent the overlaps evaluated at the known endpoint orderings. Specifically, we define

\begin{equation*}
k_1(\alpha,\beta)
\equiv
{}_{(s')}(\beta|\alpha)_{(-1)},
\end{equation*}

and

\begin{equation*}
k_2(\alpha,\gamma)
\equiv
{}_{(+1)}(\alpha|\gamma)_{(s')}.
\end{equation*}

Consequently, the two transformed overlaps can be written more compactly as
\begin{equation*}
{}_{(s')}(\beta|\alpha)_{(s)}
=
\Phi(s,-1)
e^{-\frac{1}{2}(1+s)D_\alpha}
k_1(\alpha,\beta),
\end{equation*}

and

\begin{equation*}
{}_{(-s)}(\alpha|\gamma)_{(s')}
=
\Phi^{*}(-s,+1)
e^{\frac{1}{2}(1+s)D_\alpha}
k_2(\alpha,\gamma).
\end{equation*}

We now consider the matrix elements of the proposed resolution of the identity, obtained by inserting the appropriate overlaps into the constructed integral. Applying direct substitution, we arrive at:

\begin{align*}
{}_{(s')}(\beta|(\hat{1}\otimes\hat{1})_{(s)})|\gamma)_{(s')}
={}&
N(s)
\Phi(s,-1)
\Phi^{*}(-s,+1)
\\
&\times
\int d^2\alpha\,
\left(
e^{-\frac{1}{2}(1+s)D_\alpha}k_1
\right)
\left(
e^{\frac{1}{2}(1+s)D_\alpha}k_2
\right).
\end{align*}

For convenience, we collect the factors which are independent of the integration variable into a single function, defining
\begin{equation*}
C(s)
=
N(s)
\Phi(s,-1)
\Phi^{*}(-s,+1).
\end{equation*}

We also introduce the integral
\begin{equation*}
I(s)
=
\int d^2\alpha\,
\left(
e^{-\frac{1}{2}(1+s)D_\alpha}k_1
\right)
\left(
e^{\frac{1}{2}(1+s)D_\alpha}k_2
\right).
\end{equation*}

The matrix element can therefore be expressed simply as
\begin{equation*}
{}_{(s')}(\beta|(\hat{1}\otimes\hat{1})_{(s)})|\gamma)_{(s')}
=
C(s)I(s).
\end{equation*}

To implement this procedure and solve $I(s)$, we first define an auxiliary function
\begin{equation*}
g(\alpha,\beta)
=
e^{-\frac{1}{2}(1+s)D_\alpha}
k_1(\alpha,\beta).
\end{equation*}

Substituting this definition into the expression for $I(s)$, the integral becomes
\begin{equation*}
I(s)
=
\int d^2\alpha\,
g(\alpha,\beta)
\left(
e^{\frac{1}{2}(1+s)D_\alpha}
k_2(\alpha,\gamma)
\right).
\end{equation*}

We now expand the exponential differential operator appearing in the second factor as a Taylor series \cite{shehata2025taylor}. Using the power-series expansion of the exponential, we have

\begin{equation*}
e^{\frac{1}{2}(1+s)D_\alpha}
=
\sum_{n=0}^{\infty}
\frac{1}{n!}
\left(
\frac{1+s}{2}
\right)^n
D_\alpha^n.
\end{equation*}

Substituting this expansion into the integral gives

\begin{align*}
I(s)
&=
\int d^2\alpha\,
g
\left[
\sum_{n=0}^{\infty}
\frac{1}{n!}
\left(
\frac{1+s}{2}
\right)^n
D_\alpha^n k_2
\right]
\\
&=
\sum_{n=0}^{\infty}
\frac{1}{n!}
\left(
\frac{1+s}{2}
\right)^n
\int d^2\alpha\,
g(D_\alpha^n k_2).
\end{align*}

In the second line, we have interchanged the summation and integration \cite{Fubini}, assuming sufficient convergence to justify term-wise integration.
\\

This result assumes that the overlap functions and their relevant derivatives decay sufficiently rapidly at infinity, such that all boundary contributions vanish. 

\begin{equation*}
\int d^2\alpha\,
g(D_\alpha^n k_2)
=
\int d^2\alpha\,
(D_\alpha^n g)k_2.
\end{equation*}

Using this result, we can now evaluate the integrand $I(s)$
\begin{align*}
I(s)
&=
\sum_{n=0}^{\infty}
\frac{1}{n!}
\left(
\frac{1+s}{2}
\right)^n
\int d^2\alpha\,
(D_\alpha^n g)k_2
\\
&=
\int d^2\alpha\,
\left[
\sum_{n=0}^{\infty}
\frac{1}{n!}
\left(
\frac{1+s}{2}
\right)^n
D_\alpha^n g
\right]k_2.
\end{align*}

Recognising the summation in square brackets as the Taylor expansion of the exponential differential operator, we can rewrite this expression as
\begin{equation*}
I(s)
=
\int d^2\alpha\,
\left(
e^{\frac{1}{2}(1+s)D_\alpha}g
\right)k_2.
\end{equation*}

We can now return to the original definition of the auxiliary function $g$. Substituting this definition into the expression above, we find
\begin{align*}
I(s)
&=
\int d^2\alpha\,
\left[
e^{\frac{1}{2}(1+s)D_\alpha}
e^{-\frac{1}{2}(1+s)D_\alpha}
k_1
\right]k_2.
\end{align*}

Since both exponential operators are generated by the same differential operator $D_\alpha$, they are inverses of one another. Their product therefore reduces to unity,

\begin{equation*}
e^{\frac{1}{2}(1+s)D_\alpha}
e^{-\frac{1}{2}(1+s)D_\alpha}
=
1.
\end{equation*}

It follows immediately that the integral simplifies to
\begin{equation*}
I(s)
=
\int d^2\alpha\,
k_1(\alpha,\beta)
k_2(\alpha,\gamma)
\end{equation*}

We can now evaluate this remaining integral using the resolution of the identity at $s=-1$. Recalling the known endpoint resolution, we have
\begin{equation*}
\int d^2\alpha\,
|\alpha)_{(-1)}
{}_{(+1)}(\alpha|
=
\pi(\hat{1}\otimes\hat{1}).
\end{equation*}

Consequently, substituting this result into our expression for the matrix element, we obtain the normalisation condition
\begin{equation*}
1
=
\pi C(s).
\end{equation*}

The normalisation condition ensures that the matrix elements of the proposed integral reproduce those of the identity operator. 
\\

Using the definition of $C(s)$, this can be written explicitly as
\begin{equation*}
1
=
\pi N(s)
\Phi(s,-1)
\Phi^{*}(-s,+1).
\end{equation*}

Rearranging for $N(s)$, we therefore find the general expression
\begin{equation*}
\boxed{
N(s)
=
\frac{1}{
\pi
\Phi(s,-1)
\Phi^{*}(-s,+1)
}
}
\end{equation*}

At this stage, we have determined the general normalisation in terms of the transformation function $\Phi(s,s')$.
\\

Applying the conditions on $\Phi(s,s')$ from Sec.\ref{sec6} alongside the construction in Appendix.\ref{A9} given also that $\phi(s)$ is even by construction, we find the following formula for $N(s)$

\begin{equation*}
\boxed{
N(s)
=
\frac{1}{
(2\hbar)^{\phi(s)-1}
\pi^{\phi(s)}
}
}.
\end{equation*}

Substituting this expression back into our original ansatz, we arrive at the desired generalised resolution of the identity:

\begin{equation*}
\boxed{
(\hat{1}\otimes\hat{1})_{(s)}
=
\frac{1}{
(2\hbar)^{\phi(s)-1}
\pi^{\phi(s)}
}
\int d^2\alpha\,
|\alpha)_{(s)}
{}_{(-s)}(\alpha|
},
\end{equation*}

which holds for $s\in[-1,1]$, subject to the regularity and convergence assumptions required throughout the derivation.

\subsection{Equation of motion for Purified Wave-Operator States}\label{A6}

From Eq.\ref{eq4} the purification of the wave operator $\hat{\Omega}$ for arbitrary time-independent basis states $|k\rangle$ results in:

\begin{gather*}
    |\hat{\Omega}\rangle = \sum_{k}\hat{\Omega}|k\rangle\otimes|k\rangle = (\hat{\Omega}\otimes\hat{1})|\omega\rangle\\
    |\omega\rangle = \sum_{k}|k\rangle\otimes|k\rangle.
\end{gather*}

Evolving the wave operator state using the equation of motion in Eq.\ref{eq3} gives:

\begin{gather*}
    i\hbar\partial_{t}|\hat{\Omega}\rangle = (i\hbar\partial_{t}\hat{\Omega}\otimes\hat{1})|\omega\rangle\\
    i\hbar\partial_{t}|\hat{\Omega}\rangle = (\hat{H}\hat{\Omega}\otimes\hat{1} - \hat{\Omega}\hat{H}\otimes\hat{1} -\hat{\Omega}\hat{F}\otimes\hat
    1)|\omega\rangle,
\end{gather*}

where the use of the ricochet identity \cite{mccaul2023wave} shown below will be used to manipulate the above evolution

\begin{equation*}
    (\hat{A}\otimes\hat{1})|\omega\rangle = (\hat{1}\otimes\hat{A}^{T})|\omega\rangle.
\end{equation*}

Applying the ricochet identity allows the evolution to be expressed as:

\begin{gather*}
    i\hbar\partial_{t}|\hat{\Omega}\rangle = (\hat{H}\hat{\Omega}\otimes\hat{1} - \hat{\Omega}\otimes\hat{H}^{T}-\hat{\Omega}\otimes\hat{F}^{T})|\omega\rangle\\
    i\hbar\partial_{t}|\hat{\Omega}\rangle = (\hat{H}\otimes\hat{1}- \hat{1}\otimes\hat{H}^{T}-\hat{1}\otimes\hat{F}^{T})(\hat{\Omega}\otimes\hat{1})|\omega\rangle,
\end{gather*}

where the wave operator state definition in terms of $|\omega\rangle$ can be utilised to obtain the goal expression in Eq.\ref{eq5} for the Schrödinger like evolution of our wave operator state

\begin{gather*}
    \boxed{i\hbar\partial_{t}|\hat{\Omega}\rangle = (\hat{H}\otimes\hat{1} - \hat{1}\otimes(\hat{H}+\hat{F})^{T})|\Omega\rangle}.
\end{gather*}

\subsection{Q Kernel Mapping via Anti-Normally Ordered Expectations}\label{A8}

The expectation value of any operator can be expressed purely in terms of the system density:

\begin{gather*}
    \langle \hat{O}\rangle = \mathrm{Tr}[\hat{\rho}\hat{O}].
\end{gather*}

Combining the above with Eq.\ref{eq2} alongside the cyclic properties of the trace yields:

\begin{gather*}
    \langle \hat{O}\rangle = \mathrm{Tr}[\hat{\Omega}^\dagger\hat{O}\hat{\Omega}].
\end{gather*}

The trace of this combined operator can be computed in the overcomplete basis $\{ |\alpha\rangle\}$ using its resolution of identity (\cite{rundle2021overview},\cite{schleich2015quantum})

\begin{gather*}
    \mathrm{Tr}[\hat{\Omega}^\dagger\hat{O}\hat{\Omega}] = \frac{1}{\pi}\int d^2\alpha \langle \alpha|\hat{\Omega}^\dagger\hat{O}\hat{\Omega}|\alpha\rangle,
\end{gather*}

where the matrix element within the integrand is denoted as the Q representation of this operator 

\begin{gather*}
    (\Omega^\dagger O \Omega)_{Q} = \langle \alpha| \hat{\Omega}^\dagger\hat{O}\hat{\Omega}|\alpha\rangle.
\end{gather*}

The way of expressing this $Q$ representation is via the $s=-1$ star product of these three functions

\begin{gather*}
     (\Omega^\dagger O \Omega)_{Q}  = \Omega_{Q}^\dagger \star_{-1} O_{Q} \star_{-1}\Omega_{Q},
\end{gather*}

where the adjoint function of our wave operator $\Omega_{Q}^\dagger$ can be evaluated using Dirac algebra:

\begin{equation*}
\begin{split}
\hat{\Omega}_{Q}^\dagger 
&= \langle \alpha |\hat{\Omega}^\dagger |\alpha \rangle 
= (\langle \alpha | \hat{\Omega} | \alpha \rangle)^* \\
&= \Omega^*_{Q}(\alpha,\alpha^*) \\
\therefore \ \hat{\Omega}_{Q}^\dagger 
&= \Omega_{Q}^*(\alpha,\alpha^*)
\end{split}
\end{equation*}

Upon substitution of these properties into the expectation value proposed above, this gives

\begin{gather*}
    \langle \hat{O}\rangle = \frac{1}{\pi} \int d^2\alpha \ \Omega^*_{Q}\star_{-1} O_{Q}\star_{-1}\Omega.
\end{gather*}

The Moyal star operation displays associative properties and can be applied to reorder the integral expression. The lone star identity $\int d^2 \alpha f \star g = \int d^2\alpha fg$ does not hold for $s\neq0$, so cannot be utilised the same way as in \cite{mccaul2023wave}

\begin{gather*}
    \langle \hat{O}\rangle = \frac{1}{\pi} \int d^2\alpha \ \Omega^*_{Q}(\alpha+\partial_{\alpha^*},\alpha^*) O_{Q}(\alpha+\partial_{\alpha^*},\alpha^*)\Omega_{Q}(\alpha,\alpha^*).
\end{gather*}

The expectation value of an operator can be obtained using the Husimi $Q$ representation, but it requires the operator to be in an anti-normally ordered presentation \cite{schleich2015quantum}, $O^{(-1)}(\alpha,\alpha^*)$.

\begin{gather*}
    \langle \hat{O}\rangle = \int d^2\alpha \ \ O^{(-1)}(\alpha,\alpha^*) Q(\alpha,\alpha^*)\\
    =\int d^2\alpha \  O_{P}(\alpha,\alpha^*)Q(\alpha,\alpha^*)\\
    = \int \ d^2\alpha \  O_{Q}(\alpha,\alpha^*)\star_{-1}Q(\alpha,\alpha^*)
\end{gather*}

where, in the above, we have utilised that the P representation of $\hat{O}$ is identical to its normally ordered function $O^{(-1)}(\alpha,\alpha^*)$ \cite{cahill1969density}. In the expectation above, the equality between line $2$ and line $3$ is derived in A.\ref{A11}.
\\

The Husimi Q function (\cite{rundle2021overview},\cite{schleich2015quantum},\cite{Qfunction}) stated above is the $Q$ representation of the density operator

\begin{gather*}
    Q(\alpha,\alpha^*) = \frac{1}{\pi}\langle\alpha|\hat{\rho}|\alpha\rangle =\frac{1}{\pi}\rho_{Q},
\end{gather*}

which for pure quantum states $\hat{\rho}^2=\hat{\rho}$ have the following properties under the $s=-1$ star operation

\begin{gather*}
    Q(\alpha,\alpha^*)\star_{-1}Q(\alpha,\alpha^*) = \frac{1}{\pi}Q(\alpha,\alpha^*).
\end{gather*}

Combining the Lone Star identity \cite{fialkovsky2020precise} with the expectation obtained reduces to:

\begin{align*}
\begin{split}
\langle \hat{O}\rangle 
&= \int d^2\alpha \, O_{Q}(\alpha,\alpha^*) \star_{-1}Q(\alpha,\alpha^*) \\
&= \pi \int d^2\alpha \, O_{Q}(\alpha,\alpha^*) \star_{-1} Q(\alpha,\alpha^*) \star_{-1} Q(\alpha,\alpha^*) \\
&= \pi \int d^2\alpha \, Q(\alpha,\alpha^*) \star_{-1}O_{Q}(\alpha,\alpha^*) \star_{-1} Q(\alpha,\alpha^*) \\
&= \pi \int d^2\alpha \, Q(\alpha+\partial_{\alpha^*},\alpha^*) O_{Q}(\alpha+\partial_{\alpha^*},\alpha^*) Q(\alpha,\alpha^*) \\
\end{split}
\end{align*}

which, with direct comparison with the form earlier, given that the Husimi function is always positive \cite{concise}, one finds 

\begin{gather*}
    \Omega_{Q}(\alpha,\alpha^*)= \pi Q(\alpha,\alpha^*).
\end{gather*}

The $Q$ representation of our wave operator $\Omega_{Q}$ can be expressed in terms of the trace over the coherent state projector $\Pi(\alpha) = |\alpha\rangle\langle \alpha|$ and applying the cyclic properties of the trace:

\begin{gather*}
    \Omega_{Q}(\alpha,\alpha^*) = Tr[\hat{\Omega}\hat{\Pi}(\alpha)] = Tr[\hat{\Pi}(\alpha)\hat{\Omega}].
\end{gather*}

The trace can be expressed in the purified space, using the Hilbert -Schmidt inner product  \cite{mccaul2023wave}

\begin{gather*}
    \langle\hat{A}|\hat{B}\rangle = Tr[\hat{A}^\dagger\hat{B}].
\end{gather*}

The purification of our projector to coherent states results in our purified coherent state defined above, $|\alpha)_{(-1)}$, as the projector is Hermitian, which, in combination with the trace properties

\begin{gather*}
    Tr[\hat{\Pi}(\alpha)\hat{\Omega}] = (\hat{\Pi}^\dagger(\alpha)|\hat{\Omega}\rangle = {}_{(-1)}(\alpha|\hat{\Omega}\rangle,
\end{gather*}

which can finally be recognised as the $s=-1$ phase space kernel defined above, $\Omega_{-1}(\alpha,\alpha^*)$; therefore, we find the relation between the $Q$ representation of the wave operator and our derived kernel in Sec.\ref{sec5}:

\begin{gather*}
    \Omega_{Q}(\alpha) = \Omega_{-1}(\alpha,\alpha^*)\\
    \therefore \ \ \boxed{\Omega_{-1}(\alpha,\alpha^*) = \pi Q(\alpha,\alpha^*)}.
\end{gather*}

\subsection{Connection between the $P$ and $Q$ Representation via the Expectation value of an Arbitrary Operator $\hat{O}$}\label{A11}

The expectation value for an operator $\hat{O}$ can be expressed both in terms of the $P$ and $Q$ representations:

\begin{gather*}
    \langle\hat{O}\rangle = \int d^2\alpha \ O_P(\alpha,\alpha^*)Q(\alpha,\alpha^*)\\
    = \int d^2\alpha \ O_Q(\alpha,\alpha^*)\star_{-1}Q(\alpha,\alpha^*)\\
    = \int d^2\alpha \ O_Q(\alpha+\partial_{\alpha^*},\alpha^*)Q(\alpha,\alpha^*),
\end{gather*}

where the $s=-1$ star product has been removed via an appropriate transform on $O_{Q}$.
\\

The shifted $Q$ representation acting on an arbitrary function $f(\alpha,\alpha^*)$, can be expressed as a Taylor series

\begin{equation*}
    O_Q(\alpha+\partial_{\alpha^*},\alpha^*)f(\alpha,\alpha^*) = \sum_{n=0}^{\infty}\frac{1}{n!}(\partial^{n}_{\alpha}O_{Q})(\partial^{n}_{\alpha^*}f).
\end{equation*}

The expectation value can now be expressed in terms of a summation and derivatives acting on both $O_Q$ and $Q(\alpha,\alpha^*)$

\begin{gather*}
    \langle \hat{O}\rangle = \int d^2\alpha \ \sum_{n=0}^{\infty}\frac{
    1
    }{n!}(\partial^{n}_\alpha O_{Q})(\partial^{n}_{\alpha^*}Q)\\
    = \sum_{n=0}^{\infty}\frac{1}{n!}\int d^2\alpha \ (\partial^{n}_\alpha O_{Q})(\partial^{n}_{\alpha^*}Q),
\end{gather*}

where the series and integral have been exchanged via Fubini's theorem \cite{Fubini} as the series is absolutely integrable.
\\

Applying $n$ iterations of integration by parts on $\alpha^*$, one finds that the expectation value becomes

\begin{gather*}
    \langle \hat{O}\rangle = \sum_{n=0}^{\infty}\frac{(-1)^n}{n!}\int d^2\alpha \ (\partial^{n}_{\alpha^*}\partial^{n}_\alpha O_{Q})Q(\alpha,\alpha^*)\\
    = \int d^2\alpha \ \left(\sum_{n=0}^{\infty}\frac{(-1)^n}{n!}(\partial^{n}_{\alpha}\partial^{n}_{\alpha^*} O_{Q})\right)Q(\alpha,\alpha^*),
\end{gather*}

where Fubini's theorem has again been applied, and also the order of the derivatives acting on $O_{Q}$ have been reversed. This operation is valid provided $O_{Q}(\alpha,\alpha^*)$ is a smooth function.
\\

The summation in the integrand can be changed into an exponential operator acting purely on $O_{Q}$:

\begin{gather*}
    \sum_{n=0}^{\infty}\frac{(-1)^n}{n!}(\partial^{n}_{\alpha}\partial^{n}_{\alpha^*} O_{Q}) = e^{-\partial_\alpha\partial_{\alpha^*}}O_{Q}(\alpha,\alpha^*),
\end{gather*}

where this exponential transform of the $Q$ representation of $\hat{O}$ is known as the $P$ representation \cite{schleich2015quantum}:

\begin{equation*}
    O_{P}(\alpha,\alpha^*) = e^{-\partial_\alpha\partial_{\alpha^*}}O_{Q}(\alpha,\alpha^*).
\end{equation*}

Direct substitution of this result into our integral one finds that the expectation of $\hat{O}$ becomes

\begin{gather*}
    \langle \hat{O}\rangle = \int d^2\alpha \ O_{P}(\alpha,\alpha^*)Q(\alpha,\alpha^*),
\end{gather*}

thus providing an equality between the $Q$ and $P$ formulation of the expectation value:

\begin{equation*}
    \boxed{\int d^2\alpha \ O_{Q}(\alpha+\partial_{\alpha^*},\alpha^*)Q(\alpha,\alpha^*) = \int d^2\alpha \ O_{P}(\alpha,\alpha^*)Q(\alpha,\alpha^*).}
\end{equation*}

\subsection{Formulation of Arbitrary expectation value $\langle \hat{O}\rangle_{\Omega}$ via $s$-ordered Resolution}\label{A10}

Consider an arbitrary operator $\hat{O}$ which is defined as a function of both the creation and annihilation operators $\hat{O}(\hat{a},\hat{a}^\dagger)$.
\\

The expectation value of this within the wave operator framework is defined as:

\begin{equation*}
    \langle\hat{O}\rangle_{\Omega}= \langle \hat{\Omega}|\hat{O}\otimes\hat{1}|\hat{\Omega\rangle},
\end{equation*}

where the resolution of identity introduced in A.\ref{A9} can be substituted in for general ordering $s$

\begin{equation*}
    \langle\hat{O}\rangle_{\Omega} = \frac{1}{(2\hbar)^{\phi(s)-1}\pi^{\phi(s)}}\int d^2\alpha \langle \hat{\Omega}|\alpha)_{(s)}(\alpha|_{(-s)}\hat{O}\otimes\hat{1}|\hat{\Omega}\rangle.
\end{equation*}

For symmetric and anti-normally ordered representations it is known how $\hat{O}\otimes\hat{1}$ acts on the state $|\alpha)_{(s)}$, so we propose the general transformation:

\begin{gather*}
    (\alpha|_{(s)}\hat{O}(\hat{a},\hat{a}^\dagger)\otimes\hat{1}|\chi\rangle =\\
    O\left(\alpha+\frac{1}{2}(1-s)\partial_{\alpha^*},\alpha^*-\frac{1}{2}(1+s)\partial_{\alpha}\right)(\alpha|\chi\rangle_{(s)}.
\end{gather*}

We can use these relations to now formulate the expectation in terms of shifted operators and the $ s$-ordered wave operator kernel $\Omega_{s}(\alpha)$

\begin{gather*}
    \langle \hat{O}\rangle_{\Omega}=\\
    \frac{1}{(2\hbar)^{\phi(s)-1}\pi^{\phi(s)}}\int d^2\alpha \Omega^*_{s}(\alpha,\alpha^*) O_{(-s)}^{\text{shift}}(\alpha,\alpha^*)\Omega_{(-s)}(\alpha,\alpha^*)\\
    O_{(-s)}^{\text{shift}}(\alpha,\alpha^*) =  O\left(\alpha+\frac{1}{2}(1+s)\partial_{\alpha^*},\alpha^*-\frac{1}{2}(1-s)\partial_{\alpha}\right),
\end{gather*}

where the Moyal star product for the $-s$ ordered functions can be applied to remove the derivative shifts on $O_{(-s)}(\alpha,\alpha^*)$:

\begin{equation*}
    \langle \hat{O}\rangle_{\Omega} =  \frac{1}{(2\hbar)^{\phi(s)-1}\pi^{\phi(s)}}\int d^2\alpha \ \Omega^*_{s}(O_{(-s)}\star_{(-s)}\Omega_{(-s)}).
\end{equation*}

Let's calculate a few examples to verify this relation; first, let's consider when $s=1$, the expectation becomes

\begin{gather*}
    \langle \hat{O}\rangle_{\Omega} = \frac{1}{\pi}\int d^2\alpha \ \ \Omega^*_{+1}(O_{-1}\star_{-1}\Omega_{-1})\\
    =  \frac{1}{\pi}\int d^2\alpha \ \Omega^*_{P}(O_{Q}\star_{-1}\Omega_{Q}),
\end{gather*}

where we have replaced $s=+1$ with the $P$ representation \cite{rundle2021overview} of a function with definition:

\begin{equation*}
    \hat{A}= \int d^2\alpha\  A_{P}|\alpha\rangle\langle \alpha|.
\end{equation*}

The product $O_{Q} \star_{-1}\Omega_{Q}$ is the $Q$ representation of the operator $\hat{O}\hat{\Omega}$, which can be expressed as a trace over the coherent state projector $\Pi(\alpha)=|\alpha\rangle\langle \alpha|$

\begin{gather*}
    \langle \hat{O}\rangle_{\Omega} = \int d^2\alpha \ \Omega^*_{P} Tr[|\alpha\rangle\langle \alpha| \hat{O}\hat{\Omega}]\\
     \langle \hat{O}\rangle_{\Omega} = Tr[\underbrace{\int d^2\alpha \Omega^*_{P}|\alpha\rangle\langle \alpha|}_{\hat{\Omega}^\dagger} \hat{O}\hat{\Omega}]\\
      \langle \hat{O}\rangle_{\Omega} = Tr[\hat{\Omega}^\dagger\hat{O}\hat{\Omega}] = Tr[\hat{\rho}\hat{O}].
\end{gather*}

Let's now check instead $s=-1$; the calculation below will be summarised in turn, as its steps are identical:

\begin{gather*}
     \langle \hat{O}\rangle_{\Omega} = \frac{1}{\pi}\int d^2\alpha \Omega^*_{Q}(O_{P}\star_P\Omega_P)\\
     \langle \hat{O}\rangle_{\Omega} = \frac{1}{\pi}\int d^2\alpha \langle \alpha|\hat{\Omega}^\dagger|\alpha\rangle(O_{P}\star_{+1} \Omega_P)\\
     \langle \hat{O}\rangle_{\Omega} = \int d^2\alpha Tr[|\alpha\rangle\langle\alpha| \hat{\Omega}^\dagger(O_P\star_{+1}\Omega_P)]\\
      \langle \hat{O}\rangle_{\Omega}=Tr[\hat{\Omega}^\dagger\underbrace{\int d^2\alpha \underbrace{(O_P\star_{+1}\Omega_P)}_{(O\Omega_{P})}|\alpha\rangle\langle \alpha|}_{\hat{O}\hat{\Omega}}]\\
     \therefore \ \  \langle \hat{O}\rangle_{\Omega}= Tr[\hat{\Omega}^\dagger\hat{O}\hat{\Omega}]=Tr[\hat{\rho}\hat{O}],
\end{gather*}

which gives the exact trace of the operator in terms of the density operator $\hat{\rho}$, indicating the validity of our constructed basis and its resolution.

\subsection{Alternative Basis Transformations from Bopp Algebra}\label{A7}

The classical basis $|xp\rangle$ is a complete basis in our purified Hilbert space, which displays the following resolution of identity:

\begin{equation*}
    \int\int dxdp |xp\rangle\langle xp|  = \hat{1}\otimes\hat{1}.
\end{equation*}

The operators ($\hat{x}, \hat{\theta}$) share a common eigenbasis, which can be expressed as a dual-space transformation of the original classical eigenstates in (\ref{eq11}):

\begin{gather*}
    |x,\theta\rangle = \frac{1}{\sqrt{2\pi}}\int_{-\infty}^{\infty} e^{i\theta p}|xp\rangle dp.
\end{gather*}

The action of each operator in the Bopp representation can be shown below,

\begin{gather*}
     \hat{x}|x,\theta\rangle = x|x,\theta\rangle \\
        \hat{\theta}|x,\theta\rangle = \theta|x,\theta\rangle\\
        \hat{p}|x,\theta\rangle = -i\partial_{\theta}|x,\theta \rangle\\
        \hat{\lambda}|x,\theta\rangle = -i\partial_{x}|x,\theta\rangle.
\end{gather*}

To confirm this is indeed the correct basis transformation, let's check that it's also complete by direct integration over parameters ($x, \theta$)

\begin{gather*}
    \int |x,\theta\rangle \langle x, \theta| dx d\theta = \\
    \int\left[ \frac{1}{\sqrt{2\pi}}\int_{-\infty}^{\infty} e^{i\theta p}|xp\rangle dp\right]\left[ \frac{1}{\sqrt{2\pi}}\int_{-\infty}^{\infty} e^{-i\theta p'}\langle xp| dp'\right]dx d\theta.
\end{gather*}

Performing the $\theta$ integration leaves a Dirac delta function for the momentum variable:

\begin{gather*}
    \int_{-\infty}^{\infty}e^{i\theta(p-p')}d\theta = 2\pi \delta(p-p').
\end{gather*}

Direct substitution allows for the following integrand after additionally collapsing the p' integral using the Dirac function.

\begin{gather*}
     \int |x,\theta\rangle \langle x, \theta| dx d\theta = \underbrace{\int_{-\infty}^{\infty}\int_{-\infty}^{\infty}|xp\rangle \langle xp| dxdp}_{\hat{1}\otimes\hat{1}}\\
          \therefore \ \ \int|x,\theta\rangle \langle x,\theta| dx d\theta = \hat{1}\otimes \hat{1}.
\end{gather*}

In a similar manner to how we defined a dual space for ($x, \theta$) in the classical basis, this can be extended to the ($p, \lambda$) operators,

\begin{gather*}
    |p,\lambda\rangle = \frac{1}{\sqrt{2\pi}}\int_{-\infty}^{\infty}e^{i\lambda x}|xp\rangle dx.
\end{gather*}

The overlap between the newly constructed states is inevitable due to their fundamental commutation relations in (\ref{eq10}). This overlap can be shown as [\cite{bondar2013wigner}-\cite{cabrera2015efficient}],

\begin{gather*}
    \langle p, \lambda|x, \theta\rangle = \frac{1}{2\pi}e^{i(p\theta-x\lambda)}.
\end{gather*}

Finally, allowing for these new states, which were previously defined in terms of the classical basis, to be expressed in terms of one another.

\begin{gather*}
    |p,\lambda\rangle = \frac{1}{2\pi} \int_{-\infty}^{\infty}e^{-i(p\theta-x\lambda)}|x,\theta\rangle dx d\theta
\end{gather*}

This shows that basis choice amongst Bopp operators isn't unique and can be down to which choice of commuting pairs are selected.

\subsection{Derivation and Properties of Phase Space Factor $\Phi(s,s')$}\label{A9}

To find a general form of the normalisation factor $\Phi(s,s')$, it's best to consider an example, then expand for arbitrary combinations.
\\

Consider $s=0$ where $|\alpha)_{0}=|xp\rangle$ and $s'=-1$ such that:

\begin{gather*}
    |xp\rangle = \Phi(0,-1) e^{-\frac{1}{2}\partial_\alpha\partial_{\alpha^*}}|\alpha)_{(-1)}.
\end{gather*}

Considering a state $|\hat{\Omega}\rangle=|0,0\rangle$ and taking the inner product with this on both sides of the above expression

\begin{equation*}
\begin{aligned}
\langle \hat{\Omega}|xp\rangle 
&= \Phi(0,-1)\, e^{-\frac{1}{2}\partial_{\alpha}\partial_{\alpha^*}}
\langle \hat{\Omega}|\alpha)_{(-1)} \\
\Omega_0(x,p) 
&= \Phi(0,-1)\, e^{-\frac{1}{2}\partial_{\alpha}\partial_{\alpha^*}}
e^{-|\alpha|^2}
\end{aligned}
\end{equation*}

The LHS is the Wigner kernel, which we know should be $\sqrt{2\pi\hbar}W_0(x,p)$, which should match the RHS. An important identity to use involving exponential derivatives is (\cite{gardiner2004quantum},\cite{verschuren2011coherent}):

\begin{gather*}
    e^{a \partial_{\alpha}\partial_{\alpha^*}}e^{-t|\alpha-\beta|^2} = \frac{1}{1+at}e^{-\frac{t}{1+at}|\alpha-\beta|^2},
\end{gather*}

allowing the expression on the RHS to be written in terms of a Gaussian centred around $\alpha$, which can then be mapped to $(x,p)$

\begin{equation*}
\begin{aligned}
\Omega_0(x,p) 
&= 2\Phi(0,-1)e^{-2|\alpha|^2} 
= \Phi(0,-1)\pi W(\alpha) \\
&= \Phi(0,-1)\, 2\pi\hbar\, W_0(x,p), \ \ \ W(\alpha)= 2\hbar W(x,p) \\
\therefore\quad \Phi(0,-1) 
&= \frac{1}{\sqrt{2\pi\hbar}}.
\end{aligned}
\end{equation*}

The condition in Eq.\ref{eq41} suggests that $\Phi(s,s')$ can be expressed as some quotient:

\begin{equation*}
    \Phi(s,s') = \frac{g(s)}{g(s')},
\end{equation*}

where this is the most generalised form, such that all axioms proposed are satisfied from Sec.\ref{sec6} 
\\

We now choose a particular example for $g(s)$, where the information is encoded within an arbitrary function $\phi(s)$

\begin{equation*}
    g(s) = (2\pi\hbar)^{\frac{1}{2}\phi(s)}.
\end{equation*}

The most generalised form of our normalisation function $\phi(s)$ must satisfy conditions:

\begin{gather*}
    \phi(\pm1)=1, \ \ \phi(0)=0,
\end{gather*}

provided  the ordering parameter $s\in[-1,1]$ the form is presented as a piecewise function:

\begin{equation*}
    \phi(s) = \begin{cases}
       1 & \text{if} \ \ s =\pm1\\
        0& \text{if} \ \ s=0\\
        f(s) & \text{if} \ \ \{\,s \in \mathbb{R} : -1 < s < 0\,\}
\cup
\{\,s \in \mathbb{R} : 0 < s < 1\,\}.
    \end{cases}
\end{equation*}

The endpoint conditions determine \(\phi(s)\) at \(s=-1, 0, +1\), but do not uniquely fix its form for intermediate values. 
\\

We therefore leave \(f(s)\) unspecified, representing a residual normalisation freedom for the intermediate basis states. The function \(f(s)\) is also taken to be even,  consistent with the condition imposed on \(\phi(s)\).

\subsection{Parity of Purified Cat State under Kerr Evolution}\label{A12}

To confirm we are dealing with the same quantum state in our purified Hilbert space, let's examine the parity expectation value for $|\hat{\Omega}\rangle$

\begin{equation*}
    \langle\hat{\Pi}\rangle_{\Omega}= \langle \hat{\Omega}|\hat{\Pi}\otimes\hat{1}|\hat{\Omega}\rangle.
\end{equation*}

The parity operator has two eigenvalues $\lambda=\pm1$, which for coherent states have the following properties:

\begin{gather*}
    \hat{\Pi}|\alpha\rangle = |-\alpha\rangle
\end{gather*}

if we take the extended parity operation $\hat{\Pi}\otimes\hat{1}$ and act on the state in Eq.\ref{eq46} we find the following equality:

\begin{equation*}
    (\hat{\Pi}\otimes\hat{1})|\hat{\Omega}\rangle = |\hat{\Omega}\rangle.
\end{equation*}

This then allows the expectation value of our state to be obtained:

\begin{equation*}
    \langle\hat{\Pi}\rangle_{\Omega} = 1
\end{equation*}

indicating that this mapping to our purified space preserves the relationship for the cat state and thus yields the correct dynamics under the Kerr evolution.

\bibliography{apssamp}

\end{document}